\documentclass[%
 reprint,
nofootinbib,
nobibnotes,
 amsmath,amssymb,
 aps, prd,
 longbibliography,
floatfix,
]{revtex4-2}

\usepackage{graphicx}
\usepackage{dcolumn}
\usepackage{bm}
\usepackage[normalem]{ulem}
\usepackage[english]{babel}
\usepackage{fancyhdr}
\usepackage{amsmath}
\usepackage{amssymb}
\usepackage{amsfonts}
\usepackage{psfrag}
\usepackage[utf8]{inputenc}
\usepackage[bf,footnotesize,justification=Justified,format=plain]{caption}
\usepackage[dvipsnames]{xcolor}
\usepackage[colorlinks=True, citecolor=blue, linkcolor=blue, urlcolor=blue,linktocpage]{hyperref}
\usepackage{amsthm}
\usepackage{gensymb}
\usepackage{subfig}
\usepackage{physics}
\usepackage{array}
\usepackage{tcolorbox, mathtools}
\usepackage{soul}
\tcbuselibrary{skins}
\newtcolorbox{mybox}[1][]{before=\centering, drop fuzzy shadow, enhanced, colframe=blue, fonttitle=\bfseries, title=#1, center title}
\usepackage{aas_macros}
\usepackage{cleveref}
\usepackage{dsfont}

\newcommand{\sch}{Schwarzschild }

\renewcommand{\dd}{\mathrm{d}}
\newcommand{\LL}{\mathcal{L}}
\newcommand{\EE}{\mathcal{E}}
\newcommand{\tp}{t_{\rm p}}
\newcommand{\rp}{{r_\star}_{\rm p}}
\newcommand{\phip}{\phi_{\rm p}}
\newcommand{\thp}{\theta_{\rm p}}
\newcommand{\SWSH}[1]{{}_{#1} Y_{j m}}
\newcommand{\SWSHCPX}[1]{{}_{#1} Y^*_{j m}}
\newcommand{\aq}{a^{(q)}_{\ell m j'\omega}}

\newcommand{\centra}{CENTRA, Departamento de Física, Instituto Superior Técnico – IST,
Universidade de Lisboa – UL, Avenida Rovisco Pais 1, 1049-001 Lisboa, Portugal}

\begin{document}

\title{No horizon frequencies in linear Kerr ringdown}

\author{Matteo Della Rocca}
\email{matteo.dellarocca@uniroma1.it}
\affiliation{Dipartimento di Fisica, Sapienza Universit\`a di Roma, Piazzale Aldo Moro 5, 00185, Roma, Italy}
\affiliation{INFN, Sezione di Roma, Piazzale Aldo Moro 2, 00185, Roma, Italy}
\author{Adrien Kuntz}
 \email{adrien.kuntz@tecnico.ulisboa.pt}
\affiliation{\centra}

\begin{abstract}
We investigate the role of redshift and horizon modes in the ringdown of Kerr black holes following the plunge of a small particle. Although these horizon-related contributions appear in the source term for perturbation equations, we show that they cancel in the complete waveform as a consequence of the causal structure of the Green function. Our results hold at arbitrary order in a near-horizon expansion and provide a well-defined prescription to regularize computations of quasi-normal mode amplitudes for Kerr black holes.
\end{abstract}

\date{\today}

\maketitle
\section{Introduction}
The ringdown of a perturbed black hole (BH) is commonly described as a superposition of quasi-normal modes (QNMs), whose frequencies and damping times are determined by the properties of the remnant~\cite{Kokkotas:1999bd,Nollert:1999ji,Berti:2009kk,Berti:2025hly}. Measuring several of them thus tests the nature of BHs~\cite{Dreyer:2003bv,Berti:2005ys,CalderonBustillo:2020rmh}; the LIGO-Virgo-KAGRA (LVK) collaboration now routinely performs ringdown tests~\cite{LIGOScientific:2016lio,LIGOScientific:2021sio,LIGOScientific:2026wpt}, and the loud event GW250114 has now resolved the dominant quadrupolar mode together with its first overtone~\cite{LIGOScientific:2025wao}. 
QNMs are typically associated with the light-ring, a region of spacetime where the potential governing perturbations reaches its maximum~\cite{Mashhoon:1985cya,1985ApJ...291L..33S}. 
However, recent studies of the time-domain response to a point particle plunging into a BH have reported the presence of a previously unknown signal reconstructed by filtering out the BH's QNM response, dubbed \textit{direct waves}~\cite{Oshita:2025qmn}.
These components have been proposed as probes of the near-horizon geometry~\cite{Oshita:2025qmn,Ma:2026hcb,Sun:2026mto,Lu:2025vol,Nakamoto:2026rah,Chung:2026eph,Laeuger:2026nqk}, as their instantaneous oscillation frequency and damping rate approach, at late times, integer multiples of the horizon angular velocity $\Omega_+$ and surface gravity $\kappa$, respectively. These characteristic frequencies, given by
\begin{equation}\label{eq:Mastubara_modes}
\omega^{\rm H}_{mq}=m\Omega_+-i q \kappa \ ,
\end{equation}
with $m$ the azimuthal harmonic index and $q$ an integer, are commonly referred to as \textit{Matsubara frequencies} and have been associated with both \textit{horizon}~\cite{Mino:2008at,Zimmerman:2011dx} and \textit{redshift modes}~\cite{DeAmicis:2025xuh,DeAmicis:2026wqd}. 
Although these modes have distinct physical origins, they are observationally indistinguishable in the waveform since they share the same characteristic complex frequencies.~\footnote{ We stress that these frequencies are not poles of the Green function. Rather, they are characteristic frequencies of the BH horizon. Although potentially misleading, we retain the term modes, as it is widely used in the literature. }

If such components exist, they would be an ideal target for tests of gravity and of the BH paradigm, providing a pristine probe of the near-horizon region of BHs. 
However, their very existence is currently debated. In the non-rotating case, it was shown that the amplitude of each of these modes vanishes~\cite{Kuntz:2026xep,Giataganas:2026efu}, implying that no component of the waveform decays at a rate set by an integer multiple of the BH surface gravity.
These results, together with recent Green-function decompositions of waveforms from plunging point particles~\cite{Kuntz:2025gdq,Arnaudo:2025uos,Arnaudo:2025kit,Su:2026fvj,Su:2026gmp,DeAmicis:2025xuh,DeAmicis:2026wqd,DeAmicis:2026tus,Ma:2026qbq,Kuntz:2026crc}, extending Leaver's seminal work~\cite{Leaver:1986gd}, provide a comprehensive picture of the merger-ringdown signal in the small-mass-ratio regime, which can be decomposed into a prompt response, a QNM sum, and a late-time tail. Once the point particle crosses the bounce radius (see Refs.~\cite{Arnaudo:2026tcy,DeAmicis:2026wqd} for Schwarzschild and Refs.~\cite{Ciattaglia:2026uie,Arnaudo:2026gtd} for Kerr), the prompt response vanishes identically and the waveform is entirely described by a QNM sum with dynamical amplitudes~\cite{DeAmicis:2026wqd}. These amplitudes remain time-dependent until the ringdown start time, which occurs strictly after bounce crossing for Schwarzschild plunges~\cite{Kuntz:2026crc}. After this time, the waveform consists only of constant-amplitude QNMs and a late-time tail.
Although extensions of this picture to Kerr are underway~\cite{Su:2026gmp,Arnaudo:2026gtd,Ciattaglia:2026uie}, the status of the problem remains open. In particular, it is still conceivable that horizon and redshift modes survive in the waveform with spin-dependent amplitudes that smoothly vanish in the Schwarzschild limit, despite arguments that most of the ringdown is generated near the light ring~\cite{Cheung:2026gfd}.
Recently, Dyer \textit{et al.}~\cite{Dyer:2026yex,Dyer:2026sox} have investigated the presence of direct waves in numerical-relativity waveforms of comparable-mass binary BH mergers. By independently recovering the complex frequencies of these components, they found no evidence that they approach the corresponding horizon-mode frequencies, challenging the existence of redshift and horizon modes~\cite{Oshita:2025qmn,Ma:2026hcb,Sun:2026mto,Lu:2025vol,Nakamoto:2026rah,Chung:2026eph,Laeuger:2026nqk}. 
%
%
%
%
%
%
%
%
An attempt to theoretically assess the vanishing of horizon modes in a Kerr ringdown waveform was made by Kubota \textit{et al.}~\cite{Kubota:2026qjh} and by Weller \textit{et al.}~\cite{Weller:2026wjh}. Working in the frequency domain and exploiting a near-horizon expansion of both the point-particle trajectory and the Green function for BH perturbations, they suggest that horizon modes cannot be excited by a plunging particle.
According to Ref.~\cite{Kubota:2026qjh,Weller:2026wjh}, the screening of horizon modes results from the vanishing of the frequency-domain Green function at the Matsubara frequencies.
However, as shown in Ref.~\cite{Kuntz:2025gdq,Kuntz:2026xep,Motohashi:2026mbn}, the full Green function does not vanish at $\omega_{mq}^{\rm H}$, invalidating their proof.
The aim of the present paper is thus twofold: to investigate the appearance of redshift modes in the linear ringdown of Kerr BHs and to provide a consistent reanalysis of horizon modes by systematically expanding the perturbation equations in the near-horizon region. We find that both horizon and redshift modes identically vanish, as in the non-rotating case, ruling out their presence in waveforms generated by point particles plunging into rotating BHs.
Their appearance in individual terms of the QNM expansion or in alternative representations of the waveform is instead a decomposition-dependent feature, which disappears from the complete causal signal. 
We start by defining a Green function for Kerr BHs in the time domain. This is notoriously more involved than in the \sch case, because the spheroidal harmonics basis leads to an intricate time and angular dependence~\cite{London:2020uva}, which invalidates the mode-by-mode proof that was used in the \sch case. We solve this issue by resumming the Green function and re-expanding it in the spherical harmonics basis in Sec.~\ref{sec:GF_Teukol}.  In particular, we find the causality condition for the Green function in Kerr spacetime which we relate to the maximal speed of null geodesics in Sec.~\ref{sec:KerrCausality}. We then use this new formalism to extend the vanishing proof to Kerr BHs in Sec.~\ref{sec:vanishing_theorem}. 

Our results imply that we are in apparent disagreement with several recent results of the literature~\cite{Oshita:2025qmn,Ma:2026hcb,Sun:2026mto,Lu:2025vol,Nakamoto:2026rah,Chung:2026eph,Laeuger:2026nqk}, which probe near-horizon geometry via these modes. While we believe that our vanishing theorem should stand on its own, we give our interpretation on possible reasons for this discrepancy in Sec.~\ref{sec:DW}. The reader not interested in the technical details of the proof can skip directly to this section.

%
\section{Teukolsky Green function for Kerr black holes} \label{sec:GF_Teukol}
%
We consider a Kerr BH with mass $M$ and angular momentum $M a$ and we work in Boyer-Lindquist coordinates $x=(t, r, \theta, \phi)$. In these coordinates, the location of the outer and inner horizons is given by the roots of the function $\Delta=r^2+a^2-2Mr$, i.e., $r_\pm=M\pm \sqrt{M^2-a^2}$. We define the tortoise coordinate as
\begin{equation}\label{eq:r_star_def}
    r_\star=r + \frac{2Mr_+}{r_+-r_-} \log\left(\frac{r-r_+}{2M}\right) -  \frac{2Mr_-}{r_+-r_-} \log\left(\frac{r-r_-}{2M}\right) \ .
\end{equation}
A consistent investigation of the near-horizon response of a BH to a plunging particle requires a time-domain Green function that respects causality.
%
\subsection{Setup}
%
The linear response of a Kerr BH to a gravitational perturbation can be described in terms of the Weyl scalar $\psi_4$, which satisfies the Teukolsky equation~\cite{Teukolsky:1973ha}, 
\begin{equation} \label{eq:TeukolEq}
\mathcal{J}(\rho^{-4}\psi_4)=4\pi\Sigma T\ ,
\end{equation}
where $\mathcal{J}$ is a second-order differential operator, $\rho=(r-ia \cos\theta)^{-1}$, $\Sigma=1/(\rho\bar\rho)$ and $T$ is the source term~\cite{Teukolsky:1973ha}.
In the frequency domain, the Teukolsky equation can be separated into radial and angular parts, reducing the problem to a single ordinary differential equation for the radial function $R_{\ell m\omega}$~\cite{Teukolsky:1973ha},
\begin{equation}\label{eq:radial_eq}
\Delta^2 \frac{\mathrm{d}}{\mathrm{d} r} \bigg[ \frac{1}{\Delta} \frac{\mathrm{d} R_{\ell m \omega}}{\mathrm{d} r} \bigg] - V_T R_{\ell m \omega} =  T_{\ell m \omega} \ .
\end{equation}
where 
\begin{equation}
    V_T = - \frac{K^2+4i(r-M)K}{\Delta} + 8i\omega r + \Lambda_{\ell m \omega}
\end{equation}
where $K=(r^2+a^2)\omega - a m$ and $\Lambda_{\ell m \omega} = \mathcal{A}_{\ell m \omega} + a^2 \omega^2 - 2am\omega$ with $ \mathcal{A}_{\ell m \omega}$ the separation constant of spheroidal harmonics.  
This separation follows from expanding $\psi=\rho^{-4}\psi_4$ and the source $T$ in an orthonormal basis of spin-weighted spheroidal harmonics,
$_{-2}S^{a\omega}_{\ell m}(\theta,\phi)= S_{\ell m\omega}(\theta)e^{im\phi}$:
\begin{align}
%
&\psi(x) = \int_{i \gamma - \infty}^{i \gamma+\infty} \frac{\mathrm{d} \omega}{2 \pi} e^{-i \omega t} \sum_{\ell m} R_{\ell m \omega}(r) \ _{-2}S^{a\omega}_{\ell m}(\theta,\phi) \ ,\label{eq:psi4_exp}\\
&4\pi\Sigma T\bigg|_x= \int_{i \gamma - \infty}^{i \gamma+\infty} \frac{\mathrm{d} \omega}{2 \pi} e^{-i \omega t} \sum_{\ell m} T_{\ell m \omega}(r)\  _{-2}S^{a\omega}_{\ell m}(\theta,\phi) \ ,
%
\end{align}
where $\gamma>0$ defines the contour of integration for the inverse Laplace transform. The inverse transformations are
\begin{align}
%
&R_{\ell m \omega}(r) = \int_{t_0}^{\infty} \mathrm{d} t e^{i \omega t} \int \mathrm{d} \Omega  [_{-2}S_{\ell m}^{a\omega}(\theta,\phi)]^\bot  \psi(t,r,\theta,\phi) \label{eq:R_lmw} \ ,\\
&T_{\ell m \omega}(r)=\nonumber \\
& \int_{t_0}^{\infty} \mathrm{d} t e^{i \omega t} \int \mathrm{d} \Omega  [_{-2}S^{a\omega}_{\ell m}(\theta,\phi)]^\bot 4\pi \Sigma(r,\theta)T(t,r,\theta,\phi)\ ,\label{eq:T_lmw}
%
\end{align}
where $\big[_{-2}S^{a\omega}_{\ell m}\big]^\bot=S_{\ell m\omega}(\theta)e^{-im\phi}$ is orthogonal to  $_{-2}S^{a\omega}_{\ell m}$~\cite{London:2020uva,Ma:2024qcv} and $t_0$ is the initial time. 
We have made use of the following normalization of spheroidal harmonics:
\begin{equation}
  \int \mathrm{d} \Omega \;  \ _{-2}S_{\ell m}^{a\omega}(\theta,\phi) \ _{-2}[S_{\ell' m'}^{a\omega} ( \theta,\phi)]^\bot = \delta_{\ell \ell'} \delta_{m m'} \ .
\end{equation}
A generic solution of Eq.~\eqref{eq:radial_eq} can be found via the Green function method:
\begin{align}
%
    R_{\ell m \omega}(r) &= \int_{r_+}^\infty \mathrm{d}\bar r \; G_{\ell m \omega}(r, \bar r) T_{\ell m \omega}(r) \; , \label{eq:R_sol}\\
     G_{\ell m \omega}(r, \bar r) &= i \frac{R^{H-}_{\ell m \omega}(\bar r_<) R^{\infty^+}_{\ell m \omega}(r_>)}{2  \omega A^\mathrm{in}_{\ell m \omega} \Delta^2(\bar r)} \ ,\label{eq:GreenFourierDomain}
%
\end{align}
where $r_>=\max\{r,\bar r\}$ and $r_<=\min\{r,\bar r\}$.
Here, $R^{H-}_{\ell m \omega}$ and $ R^{\infty +}_{\ell m \omega}$ are solutions of the homogeneous equation defined by the following boundary conditions:
\begin{align}
\label{eq:RH_asymp}
    R^{H-}_{\ell m \omega} &\to \Delta^2 e^{-i (\omega - m \Omega_+) r_\star}\ , & r \rightarrow r_+ \ ,\\
    \label{eq:Rinf_asymp}
    R^{\infty +}_{\ell m \omega} &\to r^3 e^{i \omega r_\star} \ ,& r  \rightarrow \infty \ ,
\end{align}
where $\Omega_+=a(2M r_+)^{-1}$ is the horizon angular velocity. 
The ingoing amplitude $A^{\rm in}_{\ell m\omega}$ in Eq.~\eqref{eq:GreenFourierDomain} is defined as
\begin{equation}
     R^{H-}_{\ell m \omega}(r) = A^\mathrm{in}_{\ell m \omega}  R^{\infty -}_{\ell m \omega}(r) + A^\mathrm{out}_{\ell m \omega}  R^{\infty +}_{\ell m \omega}(r) \ ,
\end{equation}
where $R^{\infty -}$ is the solution of the homogeneous equation such that
\begin{equation}
    R^{\infty -}_{\ell m \omega}( r) \to  r^{-1} e^{-i \omega r_\star} \; , \qquad \ r \rightarrow \infty\  .
\end{equation}
Plugging Eqs.~\eqref{eq:R_sol} and~\eqref{eq:T_lmw} in Eq.~\eqref{eq:psi4_exp}, we get the time-domain solution of the Teukolsky equation
\begin{equation} \label{eq:fieldViaGreenFunction}
    \psi(x) = 4 \pi\int \mathrm{d}^4\bar x\  G(x,\bar x)  \Sigma(\bar x)T(\bar x) \ , 
 \end{equation}
where $G(x,\bar x)$ is the Green function in the full spacetime,
\begin{equation} \label{eq:4DGreenSpheroidal}
\begin{split}
     G(x, \bar x) = \sum_{\ell m} \int \frac{\mathrm{d} \omega}{2 \pi} \ &  \ _{-2}S_{\ell m}^{a\omega}(\theta,\phi) \ _{-2}[S_{\ell m}^{a\omega} (\bar \theta,\bar\phi)]^\bot \sin\theta\\ 
     &G_{\ell m \omega}(r, \bar r) e^{- i \omega(t-\bar t)} \ .
\end{split}
 \end{equation}
 %
 %
\subsection{Time-domain Green function} \label{sec:timeDomainGreen}
A problematic aspect of Eq.~\eqref{eq:4DGreenSpheroidal} is that spheroidal harmonics depend on $\omega$, so that the time and angular dependence do not separate. As our statements on redshift modes are performed at the level of the time-domain waveform, this means that we would have \textit{a priori} to reconstruct the full 4D waveform, taking into account the angular dependence. In the \sch case, since the spherical harmonics did not depend on $\omega$, we were able to neatly separate time from angular dependence and study a spherical-harmonics expanded 2D Green function depending on $(t,r)$ only. In the Kerr case, this is no longer immediately possible. 

But there is an even more severe obstruction to defining a causal Green function in the spheroidal harmonics basis. Indeed, recently Ref.~\cite{Su:2026gmp} argued that the causality condition for a single spheroidal $\ell$ mode usually employed in \sch spacetime ($G=0$ for times such that $t-r_\star < \bar t - \bar r_\star$) does not necessarily hold in Kerr spacetime. Of course, the full 4D Green function defined in Eq.~\eqref{eq:4DGreenSpheroidal} is causal, but its individual $\ell$-modes in the spheroidal harmonics basis are not necessarily zero at early times, even if the whole sum over $\ell$ is. This is related to the existence of \textit{angular cuts} in the complex upper half-plane for the spheroidal harmonics.

We will solve all of these issues at the same time by using an expansion of spheroidal harmonics in terms of spin-weighted spherical harmonics~\cite{Newman:1966ub,Goldberg:1966uu},
\begin{equation}
    S_{\ell m \omega} (\theta) = \sum_{j=j_\mathrm{min}}^\infty b_{j m \omega}^\ell \; {}_{-2} Y_{j m}(\theta, 0)\ ,
\end{equation}
where $j_\mathrm{min} = \max (2 , |m|)$. 
An algorithm to recursively compute the coefficients $b_{j m \omega}^\ell$ of this expansion is given e.g. in Ref.~\cite{Hughes:1999bq,Cook:2014cta}. 
Finally, we can find the projection of the field $\psi$ and the source term $T$ into the spin-weighted spherical harmonic $ {}_{-2} Y_{j m}(\theta,\phi)$:
\begin{align}
    \psi_{jm}(t,r)&=\int \dd \Omega \ \psi(t,r,\theta,\phi) \ {}_{-2} Y^*_{j m}(\theta, \phi)   \ ,\\
    T_{jm}(t,r)&=\int \dd \Omega \ 4 \pi \Sigma(r,\theta) T(t,r,\theta,\phi) \ {}_{-2} Y^*_{j m}(\theta, \phi) \label{eq:Tjm}  \ .
\end{align}
Using the Green function formulas~\eqref{eq:fieldViaGreenFunction}-\eqref{eq:4DGreenSpheroidal}, we find
\begin{equation} \label{eq:psijm}
    \psi_{j m}(t, r) = \int \mathrm{d} \bar t \mathrm{d} \bar r  \sum_{ j'} G_{j j' m}(r, \bar r, t-\bar t) T_{j' m}(\bar t, \bar r) \ ,
\end{equation}
where the time-domain Green function is given by
\begin{align} \label{eq:defGjjpm}
    G_{j j' m}(r, \bar r, t-\bar t) &= \sum_{\ell} \int \frac{\mathrm{d} \omega}{2 \pi} e^{-i \omega(t-\bar t)} \nonumber \\
    &\times b_{j m \omega}^\ell  b_{j' m \omega}^\ell  G_{\ell m \omega}(r, \bar r) \ .
\end{align}
%
\subsection{Kerr causality condition} \label{sec:KerrCausality}
\begin{figure}
    \centering
    \includegraphics[width=\linewidth]{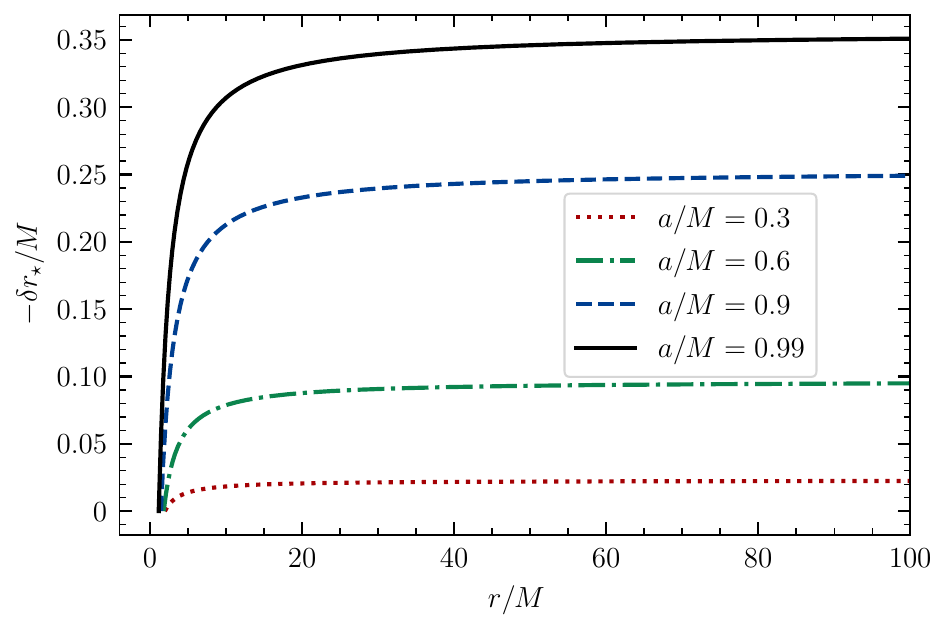}
    \caption{$\delta r_\star$ as a function of $r$ for some values of $a/M$. The function $\delta r_\star$ asymptotically approaches a nonzero constant $\delta r_\star^\infty$ that depends on $a/M$. }
    \label{fig:deltar_vs_r}
\end{figure}

%
As the Green function in Eq.~\eqref{eq:defGjjpm} is projected onto spherical harmonics, it depends explicitly on the radial coordinate and must satisfy a causality condition that forbids superluminal signal propagation along radial direction~\cite{DeAmicis:2025xuh,DeAmicis:2026wqd,viPretoriusIsrael}.
We therefore characterize the propagation speed of a light signal emitted from a point $\bar x\in\mathcal{M}$ and reaching a hypersurface of constant radius $r$. The radial propagation speed, as determined by the null geodesic equations, can be expressed in terms of the tortoise coordinate as
\begin{equation}\label{eq:sound_speed}
\begin{split}
        &\frac{\dd {r_\star}_{\rm ph}}{\dd t}=\\
        &\frac{\left(a^2+r^2\right) \sqrt{\left(a \hat{\LL}-\hat{\mathcal{E}}
   \left(a^2+r^2\right)\right)^2-\Delta \left((\hat{\LL}-a
  \hat{\mathcal{E}})^2+\hat{\mathcal{Q}}\right)}}{\hat{\mathcal{E}} \left(a^2+r^2\right)
   \Sigma +2 a M r \left(a \hat{\mathcal{E}} \sin ^2 \theta -\hat{\LL}\right)} \ ,
\end{split}
\end{equation}
where $\hat{\mathcal{E}}$, $\hat{\LL}$, and $\hat{\mathcal{Q}}$ denote the photon's conserved energy, angular momentum and Carter constant, respectively.
Hereafter, $\theta$ and $r$ are evaluated along the particle trajectory.
Eq.~\eqref{eq:sound_speed} shows that the propagation speed depends on the angle $\theta$. Since we are interested in the fastest photon reaching the hypersurface at radius $r$, we set $\theta=\pi/2$, for which the denominator is minimized. 
Defining the impact parameter $b\equiv \hat{\LL}/\hat{\mathcal{E}}$, the propagation speed in the equatorial plane takes the form
\begin{equation}\label{eq:speed_eq}
  \frac{\dd {r_\star}_{\rm ph}}{\dd t}=  \frac{\left(a^2+r^2\right) \sqrt{r \left(r^3+2 M (a-b)^2+r (a^2-b^2)\right)}}{r \left(r^3+a^2  r +2 Ma (a-b)\right)} \ .
\end{equation}
Maximizing Eq.~\eqref{eq:speed_eq} with respect to $b$, we find that the maximum propagation speed is attained at $b=0$, independently of $r$, and is given by
\begin{equation}\label{eq:light_speed}
    \frac{\dd {r_\star}_{\rm ph}}{\dd t}=\frac{a^2+r^2}{\sqrt{(r^2+a^2)^2-a^2\Delta)}} \ .
\end{equation}
Therefore, no signal propagating from $\bar x$ can exceed this characteristic speed, which determines the causality condition (see also~\cite{viPretoriusIsrael}). An alternative, more mathematically rigorous derivation is given in App.~\ref{sec:green_func_ang} (c.~f.~ Eq.~\eqref{eq:sound_speed_math}). 
Integrating this equation, we find the causality condition for the Green function. It must vanish for $t-r_\star - \delta r_\star \leq \bar t - \bar r_\star - \delta \bar r_\star$, where
\begin{equation}
 \label{eq:defX}
\quad r_\star + \delta r_\star = \int \sqrt{1-\frac{a^2 \Delta}{(r^2+a^2)^2}} \mathrm{d}r_\star\ .
\end{equation}
Here we have split the light-cone coordinate into $r_\star + \delta r_\star$, with $r_\star$ the standard tortoise coordinate defined in Eq.~\eqref{eq:r_star_def} and $\delta r_\star$ a correction which vanishes for \sch BHs. Notice that $\delta r_\star$ stays bounded on the whole range between the horizon and infinity (coming from the fact that $a^2 \Delta / (r^2+a^2)^2$ decays quickly at the horizon and at infinity). Manipulating Eq.~\eqref{eq:defX} and fixing the integration constant by requiring $\delta r_\star(r_+)=0$, we obtain
\begin{equation}\label{eq:drs_fin}
    \delta r_\star(r)  = - \int_{r_+}^r \mathrm{d}r' \frac{a^2}{r'^2+a^2+\sqrt{(r'^2+a^2)^2-a^2\Delta}} \ .
\end{equation}
Figure~\ref{fig:deltar_vs_r} shows $\delta r_\star$ as a function of $r$ for several values of $a/M$. As expected, the correction to the condition $t-r_\star<\bar t-\bar r_\star$, which naturally generalizes the Schwarzschild case to rotating BHs, increases with the spin and approaches a constant as $r\to \infty$.
We define $\delta r_\star^\infty=\lim_{r\to\infty} \delta r_\star(r)$.
Finally, accounting for causality condition, the spherical-harmonics expanded Green function $G_{j j' m}$ can be written as
\begin{align} \label{eq:GreenCausality}
    &G_{j j' m}(r, \bar r, t-\bar t) = i \Theta(U - \bar U)  \int \frac{\mathrm{d} \omega}{2 \pi} \frac{e^{-i \omega(t-\bar t)}}{2 \omega \Delta^2(\bar r)} \nonumber \\
    &\times \sum_{\ell} \frac{b_{j m \omega}^\ell  b_{j' m \omega}^\ell}{A^\mathrm{in}_{\ell m \omega}} R^{H-}_{\ell m \omega}(r_<) R^{\infty^+}_{\ell m \omega}(r_>) \ ,
\end{align}
where the $\Theta$ function ensures causality, and it depends on the light-cone coordinates $U = t - r_\star(r) - \delta r_\star(r)$ and $\bar U = \bar t -  r_\star(\bar r) - \delta  r_\star(\bar r)$. 
%

%
%
\section{Vanishing theorem extended to Kerr} \label{sec:vanishing_theorem}
%
We consider a massive particle with unit mass $m_p=1$ freely plunging into a Kerr BH.
As noted in Refs.~\cite{DeAmicis:2025xuh,Mino:2008at,Zimmerman:2011dx,Price:1971fb,Dafermos:2005eh}, redshift-mode contributions originate from the near-horizon region of the BH. 
Since causality condition forces $r\to\infty$ in the limit $\bar r\to r_+$~\cite{DeAmicis:2025xuh,Kuntz:2026xep}, we consider the gravitational signal reaching an observer at infinity.
To isolate the near-horizon behavior of $R^{H-}_{\ell m\omega}$ (see Eq.~\eqref{eq:RH_asymp}), we write
\begin{equation} \label{eq:defLambda}
    R^{H-}_{\ell m\omega}(\bar r) = \Delta^2(\bar r)\, e^{-i(\omega - m\Omega_+)\, r_\star(\bar r)}\,  e^{-i\omega\,\delta r_\star(\bar r)}\,\lambda_{\ell m\omega}(\bar r) \ ,
\end{equation}
which implicitly defines $\lambda_{\ell m\omega}$.
Using Eqs.~\eqref{eq:Rinf_asymp} and~\eqref{eq:defLambda} in Eq.~\eqref{eq:GreenCausality} yields
\begin{align} \label{eq:GreenLargeDistance}
    &G_{j j' m}(r, \bar r, t-\bar t) = i r^3 e^{i m \Omega_+  r_\star(\bar r)} \Theta(U - \bar U) \nonumber \\
    &\times \int \frac{\mathrm{d} \omega}{2 \pi} \frac{e^{-i \omega(U-\bar U)}}{2 \omega } \sum_{\ell} \frac{b_{j m \omega}^\ell  b_{j' m \omega}^\ell e^{-i \omega \delta r_\star^\infty}}{A^\mathrm{in}_{\ell m \omega}}   \lambda_{\ell m \omega}(\bar r) \ ,
\end{align}
for $r \rightarrow \infty$.
Therefore, substituting Eq.~\eqref{eq:GreenLargeDistance} into Eq.~\eqref{eq:psijm} gives
\begin{align}\label{eq:psi_jm_inf}
    &\psi_{jm}(t,r) = i r^3 \int \frac{\mathrm{d} \omega}{2 \pi} \frac{e^{-i \omega U}}{2 \omega} \sum_{\ell, j'} \frac{b_{j m \omega}^\ell b_{j' m \omega}^\ell e^{-i \omega \delta r_\star^\infty}}{A^\mathrm{in}_{\ell m \omega}} \nonumber \\
    &\times \int \mathrm{d}\bar t \mathrm{d} \bar r \Theta(U - \bar U) e^{i \omega \bar U} e^{i m \Omega_+ r_\star(\bar r)} \lambda_{\ell m \omega}(\bar r) T_{j' m}(\bar t, \bar r) \ .
\end{align}
The point-particle source term $T_{jm}$ is derived in Appendix~\ref{app:source_term}. 
To investigate possible near-horizon effects, we expand Eq.~\eqref{eq:psi_jm_inf} in the near-horizon region.
%
\subsection{Source expanded near the horizon}\label{sec:horizon_expansion}
%
Given the particle energy $\mathcal{E}$, angular momentum $\mathcal{L}$ and Carter constant $\mathcal Q$, its trajectory is described by the geodesic equations:
\begin{subequations}
\label{eq:geodesic_eqs}
\begin{align}
\frac{\dd {r_{\star}}_{\rm p}}{\dd t}&=-\frac{\left(a^2+r_{\rm p}^2\right) \sqrt{R}}{\left(a^2+r_{\rm p}^2\right) P+a \Delta \left(\mathcal{L}-a \mathcal{E} \sin ^2 \theta_{\rm p} \right)}\ ,
\label{eq:drsdt}\\ 
\frac{\dd\phi_{\rm p}}{\dd t}&=\frac{\csc ^2\theta_{\rm p}  \left(a P+\Delta  \left(\mathcal{L} \csc ^2 \theta_{\rm p} -a \mathcal{E}\right)\right)}{\left(a^2+r_{\rm p}^2\right) \csc^2 \theta_{\rm p}    P+a \Delta
    \left(\mathcal{L} \csc ^2 \theta_{\rm p} -a \mathcal{E}\right)}\ ,\\
   %
\frac{\dd \theta_{\rm p}}{\dd t}&=\frac{\pm\sqrt{\hat{\Theta}} \Delta }{\left(a^2+r_{\rm p}^2\right) P-a \Delta \left(a \mathcal{E} \sin ^2\theta_{\rm p} -\mathcal{L}\right)}\ ,
\end{align}
\end{subequations}
where 
\begin{subequations}\label{eq:geodesic_auxiliary_functions}
\begin{align}
    P&=\mathcal{E} \left(a^2+r_{\rm p}^2\right)-a \mathcal{L} \ ,\\
    R&=P^2-\Delta \left((\mathcal{L}-a \mathcal{E})^2+\mathcal{Q}+r_{\rm p}^2\right) \ ,\\
    \hat{\Theta}&=\mathcal{Q}-a^2 \left(1-\mathcal{E}^2\right) \cos ^2\theta_{\rm p} -\mathcal{L}^2 \cot ^2\theta_{\rm p} \ .
\end{align}
\end{subequations}
Note that Eq.~\eqref{eq:drsdt} differs from Eq.~\eqref{eq:sound_speed}, as the latter describes the propagation of a massless particle (see Sec.~\ref{sec:KerrCausality}). 
As shown in Appendix~\ref{app:geo_sol}, Eqs.~\eqref{eq:geodesic_eqs} can be solved recursively in the limit $r\to r_+$ in terms of $e^{-2\kappa \tp}$. Setting the arbitrary initial time $t_0$ and phase $\phi_0$ to zero, we obtain
\begin{subequations}\label{eq:geo_sol_exp}
\begin{align}
{r_{\star}}_{\rm p} &= - t_{\rm p} + \sum_{q \geq 1} \hat{\rho}^{(q)} e^{-2q \kappa  t_{\rm p}}\ , \label{eq:rstar_sol_exp}\\
\phi_{\rm p} &= \Omega_+ t_{\rm p} + \sum_{q \geq 1} \hat{\varphi}^{(q)} e^{-2 q\kappa  t_{\rm p}} \ ,\label{eq:phi_sol_exp}\\
\thp&=\sum_{q\ge0} \hat{\vartheta}^{(q)} e^{-2q\kappa \tp}\ ,
\end{align}
\end{subequations}
where 
\begin{equation}
    \kappa = \frac{r_+-r_-}{4Mr_+}
\end{equation}
is the BH surface gravity~\cite{Wald:1984rg}.
We can now perform a near-horizon expansion of the source term $T_{jm}$.
Analogously to $T_{\ell m\omega}$~\cite{Mino:1997bx,Sasaki:2003xr}, we can write $T_{jm}$ as (see also Appendix~\ref{app:source_term})
\begin{align} \label{eq:Tjm2}
    T_{jm}(t,r) &= e^{-i m \phi_{\rm p}(t)} \big[  f_{jm}(t)\, \delta (r-r_{\rm p}(t))\nonumber \\
    & + g_{jm}(t)\, \delta' (r-r_{\rm p}(t))+ h_{jm}(t)\, \delta'' (r-r_{\rm p}(t))\big] \ ,
\end{align}
where the functions $f,g$ and $h$ depend on time through the particle trajectory $r_{\rm p}(t)$ and $\theta_{\rm p}(t)$.
Using the near-horizon expansion of the geodesic motion, Eq.~\eqref{eq:geo_sol_exp}, we find~\cite{notebook}
\begin{subequations} \label{eq:fghExpansion}
\begin{align}
    f_{jm}(t) &= \sum_{q \geq 3} f_{jm}^{(q)} \big(r_{\rm p}(t)-r_+\big)^q \ , \\
    g_{jm}(t) &= \sum_{q \geq 4} g_{jm}^{(q)} \big(r_{\rm p}(t)-r_+\big)^q \ , \\
    h_{jm}(t) &= \sum_{q \geq 5} h_{jm}^{(q)} \big(r_{\rm p}(t)-r_+\big)^q \ ,
\end{align}
\end{subequations}
as $r_{\rm p}\to r_+$.
For any function $X(r)$ analytic at $r=r_+$, Eqs.~\eqref{eq:Tjm2},~\eqref{eq:fghExpansion},~\eqref{eq:rstar_sol_exp} and~\eqref{eq:phi_sol_exp} give
\begin{multline}
    \label{eq:TX}
    \int \dd r\, e^{i m\Omega_+ r_\star(r)}T_{jm}(t,r)\,X(r) =\\ e^{-2i m \Omega_+ t} \sum_{q\ge 3} l^{(q)}_{jm} \big(r_{\rm p}(t)-r_+\big)^q \ ,
\end{multline}
where the coefficients $l^{(q)}_{jm}$ depend explicitly on $X$ and its derivatives at $r_+$.
We now have all the ingredients to determine the near-horizon contribution to the final waveform.
\subsection{Waveform expanded to all orders} \label{sec:waveformAllOrders}
%

Before expanding Eq.~\eqref{eq:psi_jm_inf} near the horizon, it is convenient to express the time integral in terms of the retarded coordinate $\bar U$, rather than the time coordinate $\bar t$. This avoids radial derivatives of the step function $\Theta(U-\bar U)$ arising from the source term in Eq.~\eqref{eq:Tjm}, which would otherwise generate the so-called impulsive terms~\cite{DeAmicis:2025xuh,DeAmicis:2026wqd,Kuntz:2026xep}. As shown in Ref.~\cite{Kuntz:2026xep}, although these terms carry a nonvanishing redshift-mode amplitude, their contribution cancels in the full waveform.
After the change of variable  $\bar t\to \bar U$, Eq.~\eqref{eq:psi_jm_inf} becomes
\begin{align} \label{eq:psijmAfterChangeOfVar}
   & \psi_{jm}(t,r) = i r^3 \int \frac{\mathrm{d} \omega}{2 \pi}  \sum_{\ell, j'}\frac{b_{j m \omega}^\ell b_{j' m \omega}^\ell e^{-i \omega \left(U+\delta r_\star^\infty\right)}}{2 \omega A^\mathrm{in}_{\ell m \omega}}\nonumber\\
    &\int\mathrm{d}\bar U \Theta(U - \bar U) e^{i \omega \bar U}\int\mathrm{d} \bar r   e^{i m \Omega_+ r_\star(\bar r)} \lambda_{\ell m \omega}(\bar r) T_{j' m}(\bar U, \bar r) \ .
\end{align}
The near-horizon expansion of the normalized ingoing wavefunction $\lambda_{\ell m \omega}$ can be obtained to arbitrary order by substituting its definition~\eqref{eq:defLambda} into the radial Teukolsky equation~\eqref{eq:radial_eq} and solving recursively around $r=r_+$. We find
\begin{equation} \label{eq:lambda_exp}
\lambda_{\ell m \omega}(\bar r) = \sum_{q \geq 0} \lambda_{\ell m \omega}^{(q)} (\bar r-r_+)^{q} \ ,
\end{equation}
where $\lambda_{\ell m \omega}^{(0)}=1$.
Since $\lambda_{\ell m \omega}$ is independent of $\bar U$ and analytic at the horizon, the radial integral can be evaluated using Eq.~\eqref{eq:TX}. To perform the remaining integral over $\bar U$ in the near-horizon limit, we also need the asymptotic expansions of $r_{\rm p}(\bar U)$ and $t_{\rm p}(\bar U)$ as $\bar U\to\infty$. Using $\bar U = \bar t - r_{\star {\rm p}}(\bar t) - \delta r_{\star {\rm p}}(\bar t)$, together with $\delta r_\star(r_+)=0$ and Eq.~\eqref{eq:geo_sol_exp}, we obtain
\begin{equation}\label{eq:t_r_exp_U}
\bar t = \frac{\bar U}{2} + \sum_{q \geq 1} t^{(q)} e^{-q \kappa \bar U} \ , \quad \bar r_\star = - \frac{\bar U}{2} + \sum_{q \geq 1} r_{\star}^{(q)} e^{-q \kappa \bar U} \ .
\end{equation}
Consequently, Eqs.~\eqref{eq:TX},~\eqref{eq:rstar_sol_exp} and~\eqref{eq:t_r_exp_U} yield
\begin{multline} \label{eq:defAq}
\int\mathrm{d} \bar r   e^{i m \Omega_+ r_\star(\bar r)} \lambda_{\ell m \omega}(\bar r) T_{j' m}(\bar U, \bar r)=  \\
 \sum_{q\ge 3} a^{(q)}_{\ell m j'\omega}  e^{-i(m \Omega_+-iq\kappa) \bar U} 
\end{multline}
as $\bar U\to\infty$. In Eq.~\eqref{eq:defAq}, we note the appearance of the Matsubara frequency $\omega_{mq}^{\rm H}$ (Eq.~\eqref{eq:Mastubara_modes}).
We can then perform the integration over $\bar U$, obtaining
\begin{align} \label{eq:psijmFinal}
    \psi_{jm}(t,r) &=  r^3 \int \frac{\mathrm{d} \omega}{2 \pi} \frac{e^{-i \omega U}}{2 \omega} \sum_{\ell, j'} \frac{b_{j m \omega}^\ell b_{j' m \omega}^\ell e^{-i \omega \delta r_\star^\infty}}{A^\mathrm{in}_{\ell m \omega}} \nonumber \\
    &\times \sum_{q \geq 3} \Bigg[ a^{(q)}_{\ell m j'\omega} \;\frac{ e^{i(\omega - \omega^{\rm H}_{mq}) \bar U}}{\omega - \omega^{\rm H}_{mq}}  \Bigg]_{U_0}^U\ ,
\end{align}
where $U_0$ is chosen sufficiently late for the near-horizon expansion to be valid. By analogy with the Schwarzschild case, we expect the expansions~\eqref{eq:fghExpansion} to converge after the onset of ringdown~\cite{Kuntz:2026crc}. A precise determination of $U_0$ in the Kerr case is left for future work.
%
\subsection{Vanishing of redshift and horizon modes} \label{sec:proof}
A contribution of the waveform of frequency $\omega_{mq}^{\rm H}$ can \textit{a priori} have two distinct origins: either the upper bound of the integral in Eq.~\eqref{eq:psijmFinal} (which contains terms $\propto e^{-i \omega^{\rm H}_{mq} U} $, and is associated in the literature to the so-called redshift modes~\cite{DeAmicis:2025xuh,DeAmicis:2026wqd,Kuntz:2025gdq}), or a pole at $\omega = \omega_{mq}^{\rm H}$ (dubbed horizon mode~\cite{Mino:2008at,Zimmerman:2011dx}).
Ref.~\cite{Kubota:2026qjh} shows that the horizon modes vanish in the frequency domain.  
Their proof relies on a cancellation between the explicit simple pole at $\omega=\omega^{\rm H}_{mq}$ in Eq.~\eqref{eq:psijmFinal} and the vanishing of the Green function $G_{\ell m\omega}$ at the Matsubara frequencies. However, the latter condition is not satisfied.
Indeed, the simple poles of $A^{\rm in}_{\ell m\omega}$ at $\omega=\omega^{\rm H}_{mq}$, with $q\geq 3$, which according to Ref.~\cite{Kubota:2026qjh} are responsible for the vanishing of the Green function~\eqref{eq:GreenFourierDomain}, are actually inherited by $R^{H-}_{\ell m\omega}$~\cite{Leaver:1986gd,Leaver:1986vnb,Kuntz:2025gdq,Kuntz:2026xep,Oshita:2025qmn,Motohashi:2026mbn}. Consequently, the ratio $R^{H-}_{\ell m\omega}/A^{\rm in}_{\ell m\omega}$, and hence the Green function~\eqref{eq:GreenFourierDomain}, remains finite at these frequencies.
Nevertheless, the cancellation of horizon modes in Eq.~\eqref{eq:psijmFinal} occurs, and the key point is how the Matsubara poles enter Eq.~\eqref{eq:lambda_exp}.
The coefficients $\lambda^{(q)}_{\ell m\omega}$ of the near-horizon expansion are determined by a Frobenius recursion which introduces a denominator vanishing at $\omega^{\rm H}_{q+2}$~\cite{Motohashi:2026mbn,Kuntz:2026xep}. Hence, for $q\ge1$, $\lambda^{(q)}_{\ell m\omega}$ has a simple pole at each $\omega^{\rm H}_p$ with $3\le p\le q+2$, e.g., $\lambda^{(1)}_{\ell m\omega}$ has a pole at $\omega^{\rm H}_3$, $\lambda^{(2)}_{\ell m\omega}$ at $\omega^{\rm H}_3$ and $\omega^{\rm H}_4$, and so on. 
From Eqs.~\eqref{eq:fghExpansion} and~\eqref{eq:TX}, we see that $\aq$~\eqref{eq:defAq} depends on $\lambda_{\ell m\omega}^{(p)}$ up to $p=q-1$, and therefore exhibits simple poles at $\omega^{\rm H}_p$ with $3\le p\le q-1$.
%
%
As $A^{\rm in}_{\ell m\omega}$ has a simple poles at every Matsubara frequency, the ratio $\aq/[A^{\rm in}_{\ell m\omega}(\omega-\omega^{\rm H}_{mq})]$ has no pole at any $\omega^{\rm H}_p$. In fact, for $p<q$ the poles of $\aq$ are cancelled by the zeros of $1/A^{\rm in}$, and for $p=q$ the zero of $1/A^{\rm in}$ cancels the explicit pole $(\omega-\omega^{\rm H}_{mq})^{-1}$.
This prevents the excitation of the corresponding Matsubara modes in the waveform.
There remains the possible redshift mode dependence associated to the upper bound of the integral. This case is more subtle, and our \sch proof does not extend straightforwardly to the Kerr case essentially because the large-$\omega$ limit of the different quantities entering Eq.~\eqref{eq:psijmFinal} is much more complicated than in the \sch case. Nevertheless, we can exploit causality properties of the Green function to show that the redshift modes vanish. Since $\mathrm{Im}(\omega-\omega^{\rm H}_{mq})>0$ for any $\omega$ above the real axis, i.e., along the inverse Laplace transform contour, the upper-bound contribution can be rewritten as
\begin{equation}
    \frac{e^{i(\omega - \omega^{\rm H}_{mq})U}}{i (\omega - \omega^{\rm H}_{mq})} = - \int_U^\infty \mathrm{d}\bar U e^{i(\omega - \omega^{\rm H}_{mq}) \bar U}     \ .
\end{equation}
This is nothing else than the same integral involved in previous steps of the computation (e.g. in Eq.~\eqref{eq:psijmFinal}), but this time the retarded coordinate $\bar U$ associated to the point-particle is $\textit{outside}$ of the light-cone of the Green function. The vanishing of the upper bound then trivially boils down to noting that it is equal to the integral of the Green function (and its radial derivatives) at times $\bar U > U$, which vanishes by causality.
Note that the Green function in $G_{jj' m}$ in Eq.~\eqref{eq:defGjjpm} has a finite jump across the light cone~\cite{Pound:2021qin,Aruquipa:2026tga,Aruquipa:2026kqk}. 
It implies however that its integral is continuous on the light-cone and thus vanishes because of causality.
This is the same feature that we already noted in the \sch case, for which the integral $\int \mathrm{d}\omega /(\omega A^\mathrm{in}_{\ell m \omega})$ is nonzero and corresponds to the value of the Green function on the light-cone, while $\int \mathrm{d}\omega /(\omega A^\mathrm{in}_{\ell m \omega}(\omega-\omega_q^H))$ vanishes.
%

\section{Discussion} \label{sec:DW}

%
Compared to growing literature on redshift and horizon modes~\cite{Mino:2008at,Zimmerman:2011dx,Ma:2026hcb,Sun:2026mto,Lu:2025vol,Nakamoto:2026rah,Chung:2026eph,Kuntz:2026xep,DeAmicis:2025xuh,DeAmicis:2026wqd,Giataganas:2026efu,Weller:2026wjh,Kubota:2026qjh}, our analysis introduces new ingredients to 
establish the vanishing of redshift and horizon modes in BH waveforms at all orders in the near-horizon expansion ($r\rightarrow r_+$), extending previous results for Schwarzschild BHs~\cite{Kuntz:2026xep,Giataganas:2026efu} to rotating geometries.
First, we consistently account for causality, which is essential to establish the vanishing of redshift modes. To this end, we work directly in the time domain, after summing over all spheroidal harmonics. As discussed in Sec.~\ref{sec:timeDomainGreen}, without this resummation a causal Green function cannot even be defined at the level of a single spheroidal harmonic.
Second, we address the role of impulsive terms arising from the $\delta'$ and $\delta''$ contributions to the point-particle source of the Teukolsky equation. We show that, as in the Schwarzschild case~\cite{Kuntz:2026xep}, these terms individually carry a nonvanishing redshift-mode amplitude, which is however exactly canceled by a corresponding contribution to the full waveform. We circumvent the explicit computation of these contributions by introducing a suitable change of integration variable, $\bar t \rightarrow \bar U$ in the source integral (see Section~\ref{sec:waveformAllOrders}). 
Finally, we consider the full near-horizon expansion of the ingoing wavefunction $R^{H-}_{\ell m\omega}$~\eqref{eq:defLambda}. This makes the pole structure of $\lambda_{\ell m\omega}$ explicit, revealing a key ingredient in the screening of horizon modes.

Our results have important implications for ringdown waveform modeling. In particular, it supports the extension to Kerr BHs of the picture proposed in Ref.~\cite{Kuntz:2026crc}, according to which the observable waveform after the ringdown start time consists solely of QNMs with constant amplitudes and the late-time tail. Before the start time, the near-horizon expansions used e.g. in Eq.~\eqref{eq:psijmFinal} do not even converge, so it is meaningless to speak about horizon or redshift modes. We leave a precise estimate of the start time for Kerr BHs to future work.
Our work also indicates that the regularization procedure used in previous works~\cite{Berti:2006wq,Zhang:2013ksa,DellaRocca:2025zbe} to compute QNM amplitudes for rotating BHs is grounded in causality: in the same way as for \sch BHs~\cite{Kuntz:2026xep}, the divergences which arise in this computation are related to redshift modes, and they vanish once summing all overtones in the waveform. Regularization is therefore physically motivated, rather than merely a prescription to obtain finite QNM amplitudes.
This result also bears on recent claims of direct-wave signals in binary BH mergers, whose late-time behavior has been associated with horizon modes and the near-horizon geometry~\cite{Oshita:2025qmn,Ma:2026hcb,Sun:2026mto,Lu:2025vol,Nakamoto:2026rah,Chung:2026eph,Laeuger:2026nqk}.
These works already acknowledge the absence of waveform components with decay rates set by integer multiples of the horizon surface gravity. However, they did not provide a complete proof of this statement as they did not consider causality, the role of impulsive terms and a full near-horizon expansion of $R^{H-}_{\ell m\omega}$. Moreover, they claim the detection of frequencies ``close to'' Matsubara modes, often relying on filtered waveforms designed to remove the QNM contribution and expose the dynamics of the Teukolsky source term~\eqref{eq:T_lmw}~\cite{Oshita:2025qmn,Ma:2026hcb,Sun:2026mto,Lu:2025vol}.
Since horizon modes do not appear in the observable waveform, their eventual presence in the filtered strain cannot be interpreted as evidence for an additional physical contribution to the signal.
This interpretation is further supported by the fact that the source term itself has no invariant physical meaning, as its form depends on the choice of perturbation variable. For instance, applying the Sasaki--Nakamura transformation~\cite{Sasaki:1981sx} yields a source term whose leading asymptotic behavior involves Matsubara frequencies $\omega^{\rm H}_{mq}$ with $q\geq 1$, rather than the $q\geq 3$ contributions appearing in Eq.~\eqref{eq:psijmFinal}. This is consistent with the fact that the Sasaki--Nakamura variable reduces to the Regge--Wheeler--Zerilli variable in the \sch limit~\cite{Kuntz:2026xep}. 
The source term therefore depends on the perturbative formulation and, by itself, cannot provide independent physical information about the observable waveform.
Without entering into the details of the filtering procedures (see, however, Ref.~\cite{Cheung:2026gfd} for an interesting discussion of the rational QNM filter used in Ref.~\cite{Lu:2025vol}), our results support the interpretation that the possible appearance of Matsubara frequencies in filtered signals is a consequence of the filtering procedure itself~\cite{Ma:2026hcb,Shi:2026ugj}, rather than evidence for additional observable modes.


%
\section*{Acknowledgments}
%
We thank Vitor Cardoso, Marina De Amicis, Andrew Laeuger, Hayato Motohashi and Ling Sun for discussions.
M.D.R.~is supported by the MUR FIS2 Advanced Grant ET-NOW (CUP:~B53C25001080001) and by the INFN TEONGRAV initiative.
A.K  thanks the Fundação para a Ciência e Tecnologia (FCT), Portugal, for the financial support to the Center for Astrophysics and Gravitation (CENTRA/IST/ULisboa) through grant No. UID/PRR/00099/2025 and grant No. UID/00099/2025, as well as to the FCT project ``Gravitational waves as a new probe of fundamental physics and astrophysics'' grant agreement 2023.07357.CEECIND/CP2830/CT0003.

\appendix
\newpage
\section{Matrix Green function in the spherical harmonics space}\label{sec:green_func_ang}
%
In this Appendix we give a second, more mathematical derivation of the causality condition obeyed by the Green function in the spherical harmonics basis discussed in Sec.~\ref{sec:KerrCausality}. 
By analogy with the \sch case, we would like to give a differential equation (2-dimensional) satisfied by the Green function $G_{j j' m}(r, \bar r, t-\bar t)$ defined in Eq.~\eqref{eq:defGjjpm}. It would correspond to the differential equation satisfied by the spherical-harmonics expanded scalar $\psi_{jm}$, with the source term being delta-functions. To find the equation satisfied by $\psi_{jm}$, we start from the Teukolsky equation~\eqref{eq:TeukolEq} with the operator $\mathcal{J}$ given by
\begin{widetext}
\begin{multline} \label{eq:TeukolOperator}
    \mathcal{J}[\psi]\equiv - \left[\frac{(r^2+a^2)^2}{\Delta}-a^2\sin^2\theta\right]\partial_t^2\psi - \frac{4Mar}{\Delta}\,\partial_t\partial_\phi\psi
-\left[\frac{a^2}{\Delta}-\frac{1}{\sin^2\theta}\right]\partial_\phi^2\psi\\
+\Delta^{2}\partial_r\!\left(\Delta^{-1}\partial_r\psi\right)
+\frac{1}{\sin\theta}\partial_\theta\!\left(\sin\theta\,\partial_\theta\psi\right) -4\left[\frac{a(r-M)}{\Delta}+\frac{i\cos\theta}{\sin^2\theta}\right]\partial_\phi\psi\\
-4\left[\frac{M(r^2-a^2)}{\Delta}-r-ia\cos\theta\right]\partial_t\psi
-\left(4\cot^2\theta+2\right)\psi \ ,
\end{multline}
and plug in the decomposition $\psi = \sum_{j m} \psi_{jm} \, {}_{-2} Y_{jm}(\theta, \phi)$. Using well-known identities of the spherical harmonics, we find
\begin{align}
    \mathcal{J}[\psi] &=  \sum_{jm} \mathcal{J}_{jm} [ \psi_{jm} ]  {}_{-2} Y_{jm}(\theta, \phi) = -  \sum_{jm}  T_{jm} \;  {}_{-2} Y_{jm}(\theta, \phi), \label{eq:TeukolSphericalHarm} \\
  &\mathcal{J}_{jm} [ \psi_{jm} ]   =  -\bigg( \frac{(r^2+a^2)^2}{\Delta}-a^2\sin^2\theta\bigg) \partial_t^2\psi_{jm} -4 \bigg( \frac{M(r^2-a^2) + iM m ar}{\Delta} -(r+ia \cos \theta) \bigg) \partial_t \psi_{j m} \nonumber \\
   &+\Delta^{-2}\partial_r\!\left(\Delta^{-1}\partial_r\psi_{jm} \right) + \bigg( \frac{a^2 m^2-4i m a(r-M)}{\Delta} + 2 - j(j+1) \bigg) \psi_{jm} \ .
\end{align}
\end{widetext}
Notice that the terms in $\cos \theta$ and $\sin^2 \theta$ in this equation give rise to the spherical-spheroidal mixing. Now, in order to have the Teukolski equation~\eqref{eq:TeukolSphericalHarm} together with the decomposition of the field in~\eqref{eq:psijm}, we see that the Green function must satisfy
\begin{align} 
    &\sum_j \mathcal{J}_{jm} [ G_{j j' m}(r, \bar r, t-\bar t)] \, {}_{-2} Y_{jm}(\theta, \phi) = \nonumber \\
    &- \delta(t-\bar t) \delta(r - \bar r) \, {}_{-2} Y_{j' m}(\theta, \phi)\ .
\end{align}
It is also possible to obtain this equation starting from the definition of $G_{j j' m}$ in~\eqref{eq:defGjjpm}, using the recursion relation obeyed by the $b_{jm\omega}^\ell$ coefficients (which trades the $\sin^2 \theta$ and $\cos \theta$ terms for the separation constant of spheroidal harmonics) and then using the equation satisfied by the radial Green function, together with the completeness relations of spheroidal harmonics. Now, in order to obtain the equation satisfied by the individual $ G_{j j' m}$ components, we have to project this equation into spherical harmonics. Because of the $\sin^2 \theta$ and $\cos \theta$ terms, there will be off-diagonal couplings mixing different $j$ components together. Let us adopt a matrix notation in order to avoid clutter: we denote by $\mathds{1}_{jj'} = \delta_{j j'}$ the identity matrix in $j$-space, and by $\mathbb{C}^{(1)}$, $\mathbb{C}^{(2)}$ the two mixing matrices entering the Teukolsky equation:
\begin{align}
    \mathbb{C}^{(1)}_{j j'} &= 2 \pi \int \mathrm{d}(\cos \theta) \, \cos \theta \, {}_{-2} Y_{jm}(\theta, 0) {}_{-2} Y_{j' m}(\theta, 0) \ , \\
    \mathbb{C}^{(2)}_{j j'} &= 2 \pi \int \mathrm{d}(\cos \theta) \, \sin^2 \theta \, {}_{-2} Y_{jm}(\theta, 0) {}_{-2} Y_{j' m}(\theta, 0) \ .
\end{align}
$\mathbb{C}^{(1)}$ is nonzero only for $j'=j, j\pm 1$ and $\mathbb{C}^{(2)}$ is nonzero only for $j'=j, j\pm 1, j \pm 2$, see e.g.~\cite{Cook:2014cta} for an explicit expression of their matrix elements.
We furthermore denote $\mathbb{G}_m(r, \bar r, t-\bar t)$ the matrix Green function in $j$-space. With this notation, we can write the equation satisfied by the Green function as
\begin{equation} \label{eq:GFEqTimeDomain}
    \mathbb{O}[\mathbb{G}_m(r, \bar r, t-\bar t)] = -  \delta(t-\bar t) \delta(r - \bar r) \mathds{1} \ ,
\end{equation}
where the operator $\mathbb{O}$ reads
\begin{align} \label{eq:matrixPDE}
    \mathbb{O}   &=  -\bigg( \frac{(r^2+a^2)^2}{\Delta} \mathds{1} -a^2 \mathbb{C}^{(2)} \bigg)  \partial_t^2 \nonumber \\
    &-4 \bigg( \frac{M(r^2-a^2) + iM m ar}{\Delta} \mathds{1} -(r \mathds{1} +ia \mathbb{C}^{(1)}) \bigg) \partial_t  \nonumber \\
   &+\Delta^{2}\partial_r\!\left(\Delta^{-1}\partial_r  \right) \mathds{1} \nonumber \\
   &+ \bigg( \frac{a^2 m^2-4i m a(r-M)}{\Delta} + 2 - j(j+1) \bigg) \mathds{1} \ .
\end{align}
Eq.~\eqref{eq:GFEqTimeDomain} provides the basis for the definition of a Green function in the time domain for Kerr spacetime, in the spherical harmonics basis. In the following, we will be interested by the lightcone of this Green function: given that we had an initial perturbation at $(\bar t, \bar r)$, at which causal time does the perturbation reach the observer? This can be answered by computing the characteristic speeds of Eq.~\eqref{eq:GFEqTimeDomain}. To obtain these speeds, we use the canonical change of variable to go from the Teukolsky equation to the Sasaki-Nakamura one~\cite{Sasaki:1981sx}:
\begin{equation}
    \mathbb{G}_m = \Delta(r^2+a^2)^{-1/2} \bar{\mathbb{G}}_m \; , \quad \frac{\mathrm{d} r_\star}{\mathrm{d}r} = \frac{r^2+a^2}{\Delta} \ .
\end{equation}
Concentrating only on the second-order part of the differential equation~\eqref{eq:matrixPDE}, we get
\begin{align}
    &\Delta^{2}\partial_r\!\left(\Delta^{-1}\partial_r \mathbb{G} \right) - \bigg( \frac{(r^2+a^2)^2}{\Delta} \mathds{1} -a^2 \mathbb{C}^{(2)} \bigg)  \partial_t^2 \mathbb{G} \nonumber \\
    &\supset (r^2+a^2)^{3/2} \bigg[ \partial_{r_\star}^2 \bar{\mathbb{G}} - \bigg( \mathds{1} - \frac{a^2 \Delta}{(r^2+a^2)^2} \mathbb{C}^{(2)} \bigg) \partial_t^2 \bar{\mathbb{G}} \bigg] \ .
\end{align}
Thus, the characteristic speeds are the eigenvalues of the following operator:
\begin{equation}
    \mathbb{V} = \bigg( \mathds{1} - \frac{a^2 \Delta}{(r^2+a^2)^2} \mathbb{C}^{(2)}\bigg)^{-1/2} \ .
\end{equation}
The spectrum of the matrix $\mathbb{C}^{(2)}$ completely fills the real interval $[0,1]$. On the other hand, the light-cone propagation (or causality condition) comes from the highest characteristic speed of the system. Hence, we see that information travels at the speed
\begin{equation}\label{eq:sound_speed_math}
    \frac{\mathrm{d}r_\star}{\mathrm{d}t} = \bigg( 1 - \frac{a^2 \Delta}{(r^2+a^2)^2} \bigg)^{-1/2} \ ,
\end{equation}
which recovers the condition found with the physical argument presented in Sec.~\ref{sec:KerrCausality}. 

\section{Source term expanded in spin-weighted spherical harmonics}\label{app:source_term}
%

The source $T$ of Teukolsky equation~\eqref{eq:TeukolEq} is~\cite{Sasaki:2003xr,Breuer:1975xxx}
\begin{equation}\label{eq:Teq1}
    T=2\rho^{-4} (B'_2+{B'_2}^*) \ ,
\end{equation}
where 
\begin{subequations}\label{eq:BB}
\begin{align}
B'_2&=-\frac12\,\rho^{8}\bar\rho\;\mathcal L_{-1}\!\Big[\rho^{-4}\,\mathcal L_{0}\big(\rho^{-2}\bar\rho^{-1}\,T_{nn}\big)\Big]\nonumber\\
&-\frac{1}{2\sqrt2}\,\rho^{8}\bar\rho\,\Delta^{2}\;\mathcal L_{-1}\!\Big[\rho^{-4}\bar\rho^{2}\,\mathcal J\big(\rho^{-2}\bar\rho^{-2}\Delta^{-1}\,T_{\bar m n}\big)\Big]\ ,\\
{B'_2}^{*}&=-\frac14\,\rho^{8}\bar\rho\,\Delta^{2}\;\mathcal J\!\Big[\rho^{-4}\,\mathcal J\big(\rho^{-2}\bar\rho\,T_{\bar m\bar m}\big)\Big]\nonumber\\
&-\frac{1}{2\sqrt2}\,\rho^{8}\bar\rho\,\Delta^{2}\;\mathcal J\!\Big[\rho^{-4}\bar\rho^{2}\Delta^{-1}\,\mathcal L_{-1}\big(\rho^{-2}\bar\rho^{-2}\,T_{\bar m n}\big)\Big]\ ,
\end{align}
\end{subequations}
with
\begin{align}
    \mathcal L_s&=-\eth^*_{-s}-ia\sin\theta\,\partial_t\ ,\quad     \eth_{s}=s\cot\theta -\partial_\theta-\frac{i}{\sin\theta}\partial_\phi \  ,\\
\mathcal J&=\mathcal K-\frac{a}{\Delta}\partial_\phi\ ,  \quad \mathcal{K}=\partial_r-\frac{r^2+a^2}{\Delta}\partial_t \ .
\end{align}
The operator $\eth_s$ is the spin-raising operator, satisfying~\cite{Goldberg:1966uu}
\begin{equation}\label{eq:spin_raising_operator}
    \eth_{s} \, \SWSH{s}=\lambda_{s}\,\SWSH{s+1}\ ,
\end{equation}
where $\lambda_s=\sqrt{(j-s)(j+s+1)}$. 
Finally, $T_{nn}$, $T_{m^* n}$ and $T_{m^* m^*}$ denote the projections of the stress-energy tensor onto the Newman--Penrose tetrad~\cite{Newman:1961qr,Teukolsky:1973ha}.
Substituting Eq.~\eqref{eq:Teq1} into Eq.~\eqref{eq:Tjm}, we obtain the spin-weighted spherical harmonic mode source:
\begin{equation}
\begin{split}
        T_{jm}(t,r)=8\pi \int \dd \Omega \ & \frac{B'_2(t,r,\theta,\phi)+{B'_2}^*(t,r,\theta,\phi)}{\rho^5(r,\theta)\rho^*(r,\theta) }\\
        &_{-2}Y^*_{jm}(\theta,\phi)  \ .
\end{split}
\end{equation}
Using Eq.~\eqref{eq:BB} and Eq.~\eqref{eq:spin_raising_operator}, we can express the source as
\begin{equation}\label{eq:Tjm1}
\begin{split}
    T_{jm}(t,r)=&\int \dd \Omega \ \Big\{\bar S^{(nn)}_{jm}(t,r,\theta,\phi)+\bar S^{(m^* n)}_{jm}(t,r,\theta,\phi)\\
    &+\bar S^{(m^*m^*)}_{jm}(t,r,\theta,\phi)\Big\}\ ,
\end{split}
\end{equation}
where
\begin{subequations}\label{eq:Source_dec}
\begin{align}
    \bar S^{(nn)}_{jm}&=-4\pi\lambda_{-2} \left(\lambda_{-1}  \, \SWSHCPX{0}+2i a\rho \sin\theta  \, \SWSHCPX{-1}\right) \frac{T_{nn}}{\rho^{3}\rho^*}\nonumber\\
    &+8a\pi \partial_{t}\Bigg[\left(i  \lambda_{-2} \sin\theta \, \SWSHCPX{-1}- a\rho\sin^2\theta\, \SWSHCPX{-2}\right)\nonumber\\
    &\quad \frac{T_{nn}}{\rho^{3}\rho^*} \Bigg]+4 \pi a^2\partial_{t}^2\left[\sin^2\theta\  \SWSHCPX{-2}\frac{T_{nn}}{\rho^{3}\rho^*}\right]\ ,\label{eq:barSnn}\\
\bar{S}^{(m^*n)}_{jm}&=4 \sqrt{2} \pi\frac{  \lambda_{-2}k_1\, \SWSHCPX{-1} +i a k_2 (\rho -\rho^*) \, 
   \SWSHCPX{-2} \sin \theta   }{\rho ^3}\nonumber\\
   &\Delta T_{m^*n}-4 i \sqrt{2} \pi  a \partial_t\left[\frac{T_{m^*n}\, \SWSHCPX{-2} \Delta k_1 \sin \theta 
   }{\rho ^3}\right]\nonumber \\
    &-4 \sqrt{2} \pi \Delta\frac{ \lambda_{-2}\, \SWSHCPX{-1}+i a\, \SWSHCPX{-2} \sin \theta  (\rho -\rho^*)}{\rho ^3}\nonumber\\
   &\mathcal K[T_{m^*n}]+4 \sqrt{2}i a\pi\partial_t\left[\frac{ \mathcal K[ T_{m^*n}]\, \SWSHCPX{-2} \Delta \sin \theta}{\rho^3}\right]\ ,\\
\bar S^{(m^*m^*)}_{jm}&=-2\pi\Delta^2\SWSHCPX{-2}\rho^{-3}\rho^*\Big\{\mathcal K\big[\mathcal K[T_{m^* m^*}]\big]\nonumber\\
&+\big(8\rho-2\rho^*-2\nu\big)\mathcal K[T_{m^*m^*}]\nonumber\\
&+\big(10\rho^2-8\rho\rho^*+2{\rho^*}^2-\nu(8\rho-2\rho^*-\eta)+\nu^2\big)\nonumber\\
&T_{m^*m^*}]\Big\} \ ,
\end{align}
\end{subequations}
with 
\begin{align}
    \nu&=\frac{ima}{\Delta}\ , \quad \eta=\frac{\Delta'}{\Delta}\ ,  \qquad \epsilon=\nu+\eta \\
    k_1&= \epsilon-4 \rho -\rho^* \ ,\quad  k_2= \epsilon-2 \rho +\rho^*\ .
\end{align}
In deriving Eq.~\eqref{eq:Source_dec}, we have integrated by parts with respect to the angular variables. The resulting boundary terms vanish: at the poles, this follows from the vanishing of $\sin\theta$, while in the azimuthal direction it follows from assuming periodicity of stress-energy tensor in $\phi$. The latter condition is automatically satisfied for a point particle, since $\phi=0$ and $\phi=2\pi$ describe the same spatial point. Consequently, any $\partial_\phi$ can be replaced by $im$, since after integrating by parts it acts on ${}_{-2}Y^*_{jm}\propto e^{-im\phi}$. 
Derivatives with respect to $\theta$ can instead be manipulated using
\begin{equation}
 \int \dd\Omega f\mathcal{L}_s[g]=\int \dd \Omega \left[g\eth^*_{s-1}[f]-i a \sin \theta f \partial_t g\right] \ ,
\end{equation}
which holds for arbitrary functions  $f$ and $g$.
We also use the identity $\eth_{s+1}[\SWSH{s}\sin\theta]=\sin\theta \lambda_s\, \SWSH{s+1}$.
Finally, we use that the operators $\mathcal{L}_s$ and $\mathcal{J}$ commute.
For a point particle, the relevant projections of the stress-energy tensor onto the Newman--Penrose tetrad are
~\cite{Mino:1997bx,Sasaki:2003xr}
\begin{subequations}\label{eq:Tppsourceprojected}
\begin{align}
        T_{nn} &= \frac{C_{nn}}{\sin\theta}\delta(\theta-\theta (\tp))\delta(\phi-\phi (\tp))\ ,\\
        T_{m^*n} &= \frac{C_{m^*n}}{\sin\theta}\delta(\theta-\theta (\tp))\delta(\phi-\phi (\tp))\ ,\\
        T_{m^*m^*} &= \frac{C_{m^*m^*}}{\sin\theta}\delta(\theta-\theta (\tp))\delta(\phi-\phi (\tp))  \ ,
\end{align}
\end{subequations}
where 
\begin{subequations}\label{eq:Cpp}
\begin{align}
        C_{nn} &=\frac{Q^2}{4 \Sigma^2 \frac{\dd t}{\dd \lambda}} \delta(r-r (\tp))\ ,\\
        C_{m^*n} &= -\frac{\rho QW}{2\sqrt{2}\Sigma\frac{\dd t}{\dd \lambda}}\delta(r-r (\tp))\ ,\\
       C_{m^*m^*} &= \frac{\rho^2 W^2}{2\frac{\dd t}{\dd \lambda}}\delta(r-r (\tp))  \ ,
\end{align}
\end{subequations}
with $Q=P+\dd r/\dd \lambda$ and $W=i\sin\theta (a\EE-\LL\csc^2\theta)+\dd \theta/\dd \lambda$.
Here $\lambda$ is the Mino time, which parametrizes the particle's geodesic motion~\cite{Fujita:2009bp,vandeMeent:2019cam}. 
The angular integration of $\bar S^{(nn)}_{jm}$ in Eq.~\eqref{eq:Tjm1} can be performed straightforwardly using the Dirac delta distributions in the point-particle source~\eqref{eq:Tppsourceprojected}. 
In this case, the time derivatives can be taken outside the angular integral, so that the resulting expression, $S^{(nn)}_{jm}=\int \dd\Omega \bar S^{(nn)}_{jm}$, is formally identical to Eq.~\eqref{eq:barSnn}, with the replacement $T_{nn}\to C_{nn}$. 
Special care is required for terms involving derivatives of the source, such as $\mathcal{K}[T_{m^* n}]$, since the operator also acts on the Dirac delta distributions:
\begin{align}
    &f\mathcal{K}[T_{m^*n}]=\delta(\theta-\theta(\tp))\delta(\phi-\phi(\tp))\csc\theta \nonumber\\
    &\left(f\mathcal{K}[C_{m^* n}] -\frac{r^2+a^2}{\Delta}\left(\dot\theta\partial_\theta  +\dot\phi \partial_\phi \right)C_{m^* n}f\right) \ ,
\end{align}
where overdots denote derivatives with respect to coordinate time $t$, as defined in Eq.~\eqref{eq:geodesic_eqs}, and $f$ is a generic function of $\theta$ and $\phi$.
The same procedure can be applied to $\mathcal{K}[T_{m^*m^*}]$ and it can be iterated to obtain $\mathcal{K}[\mathcal{K}[T_{m^*m^*}]]$.
Since $\mathcal K$ commutes with the angular integration, it is convenient to use the following identities to move the action of $\mathcal K$ outside the angular integral:
\begin{subequations}\label{eq:simplifyK}
\begin{align}
   f\mathcal{K}[T_{m^*n}]&=\mathcal{K}[fT_{m^* n}]-f' T_{m^*n}\ ,\\
    f\mathcal{K}[T_{m^*m^*}]&=\mathcal{K}[fT_{m^* m^*}]-f' T_{m^*m^*} \ ,\\
    f\mathcal{K}[\mathcal{K}[fT_{m^*m^*}]]&=\mathcal{K}[\mathcal{K}[fT_{m^* m^*}]]-2\mathcal{K}[f' T_{m^*m^*}]\nonumber\\
   &+f''T_{m^*m^*} \ ,
\end{align}
\end{subequations}
for a generic function $f=f(r)$. We can then perform the angular integration using the Dirac delta distributions, evaluating all angular functions at the particle position. We finally obtain
\begin{equation}
T_{jm}(t,r)=S^{(nn)}_{jm}(t,r)+S^{(m^*n)}_{jm}(t,r)+S^{(m^*m^*)}_{jm}(t,r)\ ,
\end{equation}
with
\begin{subequations}\label{eq:Source_final}
\begin{align}
&S^{(nn)}_{jm}=-4\pi\Bigg\{\lambda_{-2}\left(\lambda_{-1}\,\SWSHCPX{0}+2ia\rho\sin\theta\,\SWSHCPX{-1}\right)\frac{C_{nn}}{\rho^{3}\rho^*}\nonumber\\
&-2 a\,\partial_t\!\left[\left(i\lambda_{-2}\sin\theta\,\SWSHCPX{-1}-a\rho\sin^2\theta\,\SWSHCPX{-2}\right)\frac{C_{nn}}{\rho^{3}\rho^*}\right]- \nonumber\\
&a^2\,\partial_t^2\!\left[\sin^2\theta\,\SWSHCPX{-2}\,\frac{C_{nn}}{\rho^{3}\rho^*}\right]\ \Bigg\}\ ,\\[4pt]
&S^{(m^*n)}_{jm} =-4\sqrt2\,\pi\Delta\,\Bigg\{-ia\,\partial_t\mathcal K\!\left[\frac{\sin\theta\,\SWSHCPX{-2}}{\rho^3}\,C_{m^*n}\right]\nonumber\\
&+\mathcal K\!\left[\frac{\lambda_{-2}\,\SWSHCPX{-1}+ia\sin\theta\,(\rho-\rho^*)\,\SWSHCPX{-2}}{\rho^3}C_{m^*n}\,\right] \nonumber\\
&-\frac{C_{m^*n}}{\rho^3}\Big(\lambda_{-2}\,(\epsilon-\rho-\rho^*)\,\SWSHCPX{-1}\nonumber\\
&+ia\,\epsilon\sin\theta\,(\rho-\rho^*)\,\SWSHCPX{-2}\Big)\nonumber\\
&+ia\,\partial_t\!\left[\frac{(\epsilon-\rho-\rho^*)\sin\theta\,\SWSHCPX{-2}}{\rho^3}\,C_{m^*n}\right]\Bigg\}\ ,\\[4pt]
&S^{(m^*m^*)}_{jm}=-2\pi\Delta^2\,\Bigg\{\mathcal K\Big[\mathcal K\big[\SWSHCPX{-2}\,\rho^{-3}\rho^*\,C_{m^*m^*}\big]\Big]\nonumber\\
&+2\,\mathcal K\big[(\rho-\nu)\,\SWSHCPX{-2}\,\rho^{-3}\rho^*\,C_{m^*m^*}\big]\nonumber\\
&+\nu\,(\nu-2\rho-\eta)\,\SWSHCPX{-2}\,\rho^{-3}\rho^*\,C_{m^*m^*}\Bigg\}\ ,
\end{align}
\end{subequations}
where we used
\begin{align}
\mathcal K[\Delta^2f]&=\Delta^2\big(\mathcal K[X]+2\eta f\big)\ ,\\
f\mathcal K\big[\mathcal K[\Delta^2f]\big]&=\Delta^2\Big(\mathcal K\big[\mathcal K[f]\big]+4\,\mathcal K[\eta f]+\big(4\eta^2-2\eta'\big)f\Big)
\end{align}
for a generic function $f=f(r)$, and all angular functions are evaluated at the particle position, $\theta=\theta(\tp)$, $\phi=\phi(\tp)$.
Therefore time derivative applies along the particle trajectory:
\begin{equation}
    \partial_t=\dot r_{\rm p} \partial_r +\dot \theta_{\rm p} \partial_\theta \ .
\end{equation}
Applying all derivatives, and using Eq.~\eqref{eq:Cpp}, the source term can be expanded as
\begin{align} 
    &T_{jm}(t,r) =  e^{-i m \phip(t)} \big( c_{0jm}(r) \delta (r-r_{\rm p}(t)) \nonumber \\
    &+  c_{1jm}(r) \delta' (r-r_{\rm p}(t)) +  c_{2jm}(r) \delta'' (r-r_{\rm p}(t))\big) \ ,
\end{align}
which is equivalent to expression~\eqref{eq:Tjm2} throught the identities (see also~\cite{notebook})
\begin{subequations}
\begin{align}
    f_{jm}(t)&=\Big[c_{0jm}(r)-\partial_r c_{1jm}(r)+\partial^2_r c_{2jm}(r)\Big]_{r=r_{\rm p}(t)} \ ,\\
    g_{jm}(t)&=\Big[c_{1jm}(r)-2\,\partial_r c_{2jm}(r)\Big]_{r=r_{\rm p}(t)} \ ,\\
    h_{jm}(t)&=c_{2jm}(r)\Big|_{r=r_{\rm p}(t)} \ .
\end{align}
\end{subequations}
\section{Expanding the geodesic motion at the horizon to all orders}\label{app:geo_sol}
%
We construct a recursive solution to Eqs.~\eqref{eq:geodesic_eqs} in terms of power of $e^{-2\kappa\tp}$ by expanding around the outer horizon, $r=r_+$. 
We first rewrite Eq.~\eqref{eq:r_star_def} as
\begin{equation}\label{eq:r_star_def_2}
    e^{2 \kappa r_\star} = e^{2 \kappa r} \bigg( \frac{r-r_+}{2 M} \bigg) \bigg( \frac{r-r_-}{2M} \bigg)^{-r_-/r_+} \ .
\end{equation}
A recursive inversion of Eq.~\eqref{eq:r_star_def_2} yields
\begin{equation}
\label{eq:r_star_exp}
    \frac{r-r_+}{2M} = \sum_{q \geq 1}c_q e^{2q \kappa r_\star} \ ,
\end{equation} 
where the coefficients $c_q$ are irrelevant for our purposes. Thus, expanding in powers of $r-r_+$ is equivalent to expanding in powers of $e^{2\kappa r_\star}$.
At leading order in $e^{2\kappa r_\star}$, or equivalently in $r-r_+$, the geodesic equations~\eqref{eq:geodesic_eqs} reduce to~\cite{Mino:2008at,Nakamoto:2026rah}
\begin{subequations}\label{eq:geo_traj_lo}
\begin{align}
    \frac{\mathrm{d} r_{\star \rm p}}{\mathrm{d} t_{\rm p}}& = - 1+ \mathcal{O}\left(e^{2\kappa \rp}\right) \ , \\
    \frac{\mathrm{d} \phi_{\rm p}}{\mathrm{d} t_{\rm p}} &= \Omega_{+} + \mathcal{O}(e^{2\kappa \rp})\ , \\
     \frac{\mathrm{d} \theta_{\rm p}}{\mathrm{d} t_{\rm p}} &=\vartheta_1e^{2\kappa \rp}+  \mathcal{O}(e^{4\kappa \rp}) \ , \quad \vartheta_1\equiv\pm\frac{ \kappa\sqrt{\hat{\Theta}(\theta_+)}}{Mr_+(\mathcal{E}-a\LL)}\ ,
\end{align}
\end{subequations}
where $\hat{\Theta}$ is defined in Eqs.~\eqref{eq:geodesic_auxiliary_functions}, and $\theta_+$ denotes the polar angle at which the particle crosses the horizon. 
Integrating Eqs.~\eqref{eq:geo_traj_lo}, we obtain~\cite{Nakamoto:2026rah}
\begin{subequations}
\begin{align}
\label{eq:rs_sol_lo}
{r_\star}_{\rm p}&=-\tp+\mathcal{O}(e^{-2\kappa t_{\rm p}}) \ ,\\
\phi_{\rm p}&=\Omega_+ \tp+\mathcal{O}(e^{-2\kappa t_{\rm p}}) \ , \\
\theta_{\rm p}&=\theta_+-\frac{\vartheta_1}{2\kappa}e^{-2\kappa \tp}+\mathcal{O}(e^{-4\kappa t_{\rm p}})  \ ,
\end{align}
\end{subequations}
where we set the initial time $t_0$ and phase $\phi(t_0)$ to zero.
We now proceed recursively to higher orders. At next-to-leading order, substituting the leading-order solution and expanding Eqs.~\eqref{eq:geodesic_eqs} in power of $e^{-2\kappa \tp}$  gives
\begin{subequations}\label{eq:geo_traj_next_lo}
\begin{align}
    \frac{\mathrm{d} r_{\star \rm p}}{\mathrm{d} t_{\rm p}}& = - 1+ \rho_1 e^{-2\kappa \tp}+\mathcal{O}\left(e^{-4\kappa \tp}\right) \ , \\
    \frac{\mathrm{d} \phi_{\rm p}}{\mathrm{d} t_{\rm p}} &= \Omega_{+} + \varphi_1e^{-2\kappa \tp}+\mathcal{O}\left(e^{-4\kappa \tp}\right) \ , \\
     \frac{\mathrm{d} \theta_{\rm p}}{\mathrm{d} t_{\rm p}} &=\vartheta_1 e^{-2\kappa \tp}+\vartheta_2 e^{-4\kappa \tp}+  \mathcal{O}(e^{-6\kappa \tp}) \ ,
\end{align}
\end{subequations}
where the explicit expressions for the expansion coefficients $\rho_1$, $\varphi_1$ and $\vartheta_1$ are lengthy and are therefore omitted.
Integrating Eqs.~\eqref{eq:geo_traj_next_lo} yields
\begin{subequations}\label{eq}
\begin{align}
\rp&=-t_{\rm p} -\frac{\rho_1}{2\kappa} e^{-2\kappa t_{\rm p}}+\mathcal{O}(e^{-4\kappa t_{\rm p}}) \ ,\\
\phi_{\rm p}&=\Omega_{+} t_{\rm p} -\frac{\varphi_1}{2\kappa} e^{-2\kappa t_{\rm p}}+\mathcal{O}(e^{-4\kappa t_{\rm p}}) \ ,\\
\theta_{\rm p}&=\theta_+-\frac{\vartheta_1}{2\kappa} e^{-2\kappa t_{\rm p}}-\frac{\vartheta_2}{4\kappa} e^{-4\kappa t_{\rm p}}+\mathcal{O}(e^{-6\kappa t_{\rm p}}) \ .
\end{align}
\end{subequations}
To construct the next-to-next-to-leading-order solution, we substitute these expressions into Eqs.~\eqref{eq:geodesic_eqs} and expand the resulting equations to the next order. 
The trigonometric functions can be again directly expanded in powers of $e^{-2\kappa t_{\rm p}}$, whereas the radial dependence requires now some additional care. To this end, we note $e^{\rho_1 e^{-2\kappa \tp}}=1+e^{-2\kappa \tp}+\mathcal{O}(e^{-4\kappa\tp})$, and thus
\begin{equation}
\label{eq:exp_et_3rd}
e^{2\kappa \rp}=e^{2\kappa \tp}e^{\rho_1 e^{-2\kappa \tp}}=e^{-2\kappa t_{\rm p}}-\rho_1e^{-4\kappa t_{\rm p}}+\mathcal{O}(e^{-6\kappa t_{\rm p}}) \ .
\end{equation}
It follows that $r-r_+$, and hence any function of $r$ can be expanded in powers of $e^{-2\kappa t_{\rm p}}$. This reasoning extends recursively to arbitrary order: a near-horizon expansion through order $N$ is equivalent to an expansion in powers of $e^{-2\kappa t_{\rm p}}$ through $e^{-2N\kappa t_{\rm p}}$. Accordingly, the geodesic equations at arbitrary order take the form
\begin{subequations}\label{eq:geo_N_order}
\begin{align}
    \frac{\mathrm{d} r_{\star \rm p}}{\mathrm{d} t_{\rm p}}& = \sum_{q\ge0}^N \rho_q e^{-2q\kappa\tp}+\mathcal{O}\left(e^{-2(N+1)\kappa \tp}\right) \ , \\
    \frac{\mathrm{d} \phi_{\rm p}}{\mathrm{d} t_{\rm p}} &= \sum_{q\ge0}^N \varphi_q e^{-2q\kappa\tp}+\mathcal{O}\left(e^{-2(N+1)\kappa \tp}\right) \ , \\ 
     \frac{\mathrm{d} \theta_{\rm p}}{\mathrm{d} t_{\rm p}} &=\sum_{q\ge1}^N \vartheta_q e^{-2q\kappa\tp}+\mathcal{O}\left(e^{-2(N+1)\kappa \tp}\right) \ , 
\end{align}
\end{subequations}
where $\rho_0= -1$ and $\varphi_0=\Omega_+$. 
This establishes that Eqs.~\eqref{eq:geo_sol_exp} provide the near-horizon expansion of the geodesic motion.
%
%
\bibliography{bib}
\end{document}